\documentclass[aps,prd,reprint,superscriptaddress,nofootinbib]{revtex4-2}

\usepackage{amsmath,amssymb,mathtools}
\usepackage{bm}
\usepackage{hyperref}
\usepackage{xcolor}

\begin{document}

\title{Generalized Symmetries in Composite Higgs Models}

\author{Mohamed M. Anber}
\affiliation{Department of Mathematical Sciences, Durham University,
Durham DH1 3LE, United Kingdom}
\email{Co-corresponding author: mohamed.anber@durham.ac.uk}

\author{Ning Chen}
\affiliation{School of Physics, Nankai University,
Tianjin 300071, China}
\email{Co-corresponding author: chenning\_symmetry@nankai.edu.cn}

\author{Da Liu}
\affiliation{School of Physics, Shandong University,
Jinan, Shandong 250100, China}
\email{Co-corresponding author: liuda@sdu.edu.cn}

\begin{abstract}
We ask what generalized global symmetries imply for composite Higgs
models. In the perturbative gaugeless limit, $g,g'\to0$, the electroweak
gauge fields contract to an Abelian sector with electric and magnetic
one-form symmetries. We show that these one-form symmetries
are spectators. They are compatible with every local interaction built
from field strengths and neutral fields, to all orders in derivatives,
and therefore impose no selection rule on polarizations or helicities. Their practical content is a
classification in which every operator carries two independent labels:
its compatibility with the limiting one-form currents, and the order in
$g$ and $g'$ at which its Wilson coefficient is generated. Strong
transverse-vector scattering that survives the gaugeless limit, as in the
Remedios scenario, appears in this language as one-form-compatible
interactions at zeroth order in the weak couplings. Its observation would
show that the transverse sector of the gaugeless limit is strongly
interacting, with deviations from the limiting conservation laws
suppressed by $g/g_*$. Genuine constraints
arise only when the magnetic one-form symmetry of an Abelian gauge field
combines with the flavor symmetry of the strong sector into a 2-group.
This requires an additional Abelian gauge field with mixed anomalies, is
impossible for cosets with a simple global group, arises naturally in
QCD-like cosets with gauged hyperbaryon number, and cannot be carried by
a composite Remedios vector.
\end{abstract}

\maketitle

\section*{Introduction}

Symmetries are the backbone of modern physics: they provide a fundamental organizing principle by arranging physical observables into representations of symmetry structures. Traditionally, symmetries were understood as transformations acting locally on pointlike operators. Over the past decade, however, this notion has undergone a profound generalization \cite{Gaiotto:2014kfa}. It now encompasses \emph{higher-form symmetries}, which act on extended objects; \emph{higher-group symmetries}, which intertwine symmetry transformations acting on objects of different dimensionalities; and \emph{noninvertible symmetries}, whose symmetry operations need not possess inverses. These extensions are collectively referred to as \emph{generalized global symmetries}. See Refs.\cite{Cordova:2022qtz,Anber:2021upc,Koren:2024xof,Delgado:2024pcv,Alonso:2026vnr, Xu:2026frw,Alonso:2025rkk,Li:2024nuo,Cordova:2024ypu,Wang:2021ayd,Cordova:2023her,Reece:2023iqn,Davighi:2024zjp,Davighi:2024zip,Choi:2023pdp,Anber:2024gis,Brennan:2020ehu,Sehayek:2026pvu,Suzuki:2026xvf} for a non-comprehensive list of generalized-symmetry applications in particle physics phenomenology.

Beyond enlarging the possible types of symmetry, this perspective also raises an important question about their origin and robustness. A symmetry relevant to a low-energy description need not be a fundamental symmetry of the microscopic theory, but may arise accidentally at a given order in an effective field theory (EFT), emerge in a particular dynamical or parametric limit, or be only approximately realized because of small explicit symmetry-breaking deformations. In the latter case, the usefulness of the symmetry depends not only on the smallness of the breaking parameters, but also on whether the observables of interest are dominated by dynamics that survives in the symmetric limit.

A familiar example is the $SU(2)_L\times SU(2)_R$ chiral flavor symmetry of QCD. In the limit $m_u,m_d\to0$, and neglecting electromagnetism, this symmetry is exact and is spontaneously broken to the diagonal subgroup $SU(2)_V$, with the pions arising as the corresponding Goldstone bosons. In the real world, the symmetry is explicitly broken by the light-quark masses and by electromagnetic interactions, which distinguish the up and down quarks through their different electric charges. Since $m_{u,d}\ll\Lambda_{\rm QCD}$ and the electromagnetic coupling is weak, these effects may be treated as perturbations around the chirally symmetric limit, rendering the pions pseudo-Goldstone bosons and making chiral symmetry a powerful organizing principle for their interactions.

The usefulness of the chiral symmetry is nevertheless scale dependent. In the chiral regime, $m_\pi\lesssim p\ll\Lambda_\chi\sim4\pi f_\pi$, the dynamics is naturally organized as an expansion around the symmetric theory: derivative interactions dominate, while quark-mass and electromagnetic effects enter as controlled symmetry-breaking corrections. At much smaller momenta, $|\mathbf p|\ll m_\pi$, pions may instead be treated as nonrelativistic degrees of freedom, and the full nonlinear chiral symmetry need no longer provide the most economical description of the leading observables. For example, sufficiently soft photon scattering from a charged pion is governed at leading order by electromagnetic gauge invariance and the pion charge, whereas the underlying chiral dynamics enters through subleading structure-dependent quantities such as polarizabilities. Thus, an approximate symmetry can remain encoded in an EFT even in a regime where it is no longer the most useful organizing principle for the leading observable.

In this paper, we apply the same questions to the electroweak sector of composite Higgs models. Let $g'$ and $g$ denote, respectively, the hypercharge $U(1)_Y$ and weak $SU(2)_L$ gauge couplings. In the perturbative gaugeless limit, $g,g'\to0$, the electroweak gauge fields decouple from matter currents and the non-Abelian self-interactions of the weak gauge bosons disappear. At the level of the local perturbative Lagrangian, the gauge sector therefore contracts to four decoupled Abelian gauge fields. Their equations define four electric and four magnetic closed two-form currents. If the contracted fields are completed as compact $U(1)$ gauge fields with the corresponding Wilson and 't~Hooft line spectra, the symmetry group is
\begin{equation}
U(1)^4_{e,[1]}\times U(1)^4_{m,[1]} .
\label{eq:group}
\end{equation}
The local currents alone do not determine this compact global group: their periods and the genuine line operators retain information about the ultraviolet gauge group and its quotient \cite{Gaiotto:2014kfa,Tong:2017oea}. We therefore use Eq.~\eqref{eq:group} as a conditional shorthand for the compact Maxwell completion, rather than claiming that the $SU(2)_L$ theory literally becomes three independent compact $U(1)$ theories.

The question we address is whether this enhanced symmetry supplies information beyond conventional spurion counting,\footnote{A \emph{spurion} is a coupling that explicitly breaks a symmetry. Formally promoting it to a background field that transforms under the symmetry makes the Lagrangian invariant, and the symmetry then dictates in which combinations, and at which powers, the coupling can appear in any symmetry-violating effect; the quark mass matrix for the chiral symmetry of QCD is the standard example. \emph{Spurion counting} is the organization of effective-field-theory coefficients by powers of such couplings. Here the relevant spurions are $g$ and $g'$, whose vanishing restores the one-form symmetries of the gaugeless limit. We say that a symmetry is meaningful in a \emph{spurionic} sense when it is exact only in the limit in which its spurions vanish, and at finite values of the spurions is used to determine the powers of the spurions that accompany each symmetry-violating effect, rather than as an approximately conserved current of the full theory. For the one-form symmetries only this counting aspect is used: $g$ and $g'$ are not promoted to backgrounds transforming under them.} and, if not, which generalized-symmetry structure does. Our answers are the following.
\begin{enumerate}
\item \emph{The gaugeless one-form symmetries are spectators.} The leading high-energy longitudinal dynamics survives the gaugeless limit, but it lives in the Goldstone sector, which is neutral under the one-form symmetries. Local interactions built from Abelian field strengths and neutral fields preserve the one-form conservation laws to all orders in ordinary derivatives. The one-form symmetry therefore neither generates the longitudinal amplitudes nor imposes a polarization or helicity selection rule, and it places no constraint on the Goldstone coset.
\item \emph{Its practical content is a two-label classification.} Every operator should carry two independent labels: whether it is compatible with the limiting one-form currents, and the order in $g,g'$ at which its Wilson coefficient is generated (Table~\ref{tab:labels}). In conventional composite Higgs models, all one-form-compatible field-strength interactions vanish with powers of $g$ and $g'$. Strong transverse-vector scattering in the gaugeless limit, as in the Remedios scenario \cite{Liu:2016idz}, corresponds to the same one-form-compatible operators at zeroth order in the weak couplings. Observing it would show that the transverse sector of the gaugeless limit is strongly interacting, with deviations from the limiting conservation laws suppressed by $g/g_*$. If transverse scattering is instead suppressed by $g$ and $g'$, this sector is free and the one-form symmetry adds nothing beyond spurion counting. Since light charged fermions break the electric one-form symmetry at all energies of interest, it is meaningful only in this limiting, spurionic sense; the magnetic one-form symmetry of hypercharge, by contrast, is exact up to the monopole scale (Sec.~\ref{sec:longitudinal}).
\item \emph{The organization is useful in a specific window,} $\max(gf,g'f)\, \text{or}\, \sqrt{\frac{g}{g_*}} m_*\ll E\ll m_*$, depending on the scattering process,  away from forward and backward exchange poles. Here, $f$ is the Goldstone decay constant and $m_*$ is the resonance scale of the new strong sector. 
\item \emph{Genuine constraints require a 2-group.} The one-form symmetry of an Abelian gauge field constrains the strong dynamics only when it mixes with the flavor symmetry of the strong sector. This requires an additional Abelian gauge field with mixed anomalies, and it then restricts the vacuum and the spectrum of the composite sector. Such a structure is impossible for cosets with a simple global group, is natural for QCD-like cosets with gauged hyperbaryon number, and cannot be carried by a composite Remedios vector. These results are derived in the companion paper \cite{Companion} and summarized in Sec.~\ref{sec:phenomenology}.
\end{enumerate}

\section{Longitudinal vector-boson scattering and the one-form-symmetric gaugeless limit}
\label{sec:longitudinal}

Longitudinal electroweak vector-boson scattering directly probes the dynamics responsible for electroweak symmetry breaking. In the Standard Model, Higgs exchange cancels the energy growth that would otherwise occur in amplitudes involving longitudinally polarized $W$ and $Z$ bosons. In theories with a nonstandard electroweak symmetry-breaking sector, and in particular in composite Higgs models~\cite{Agashe:2004rs,Contino:2003ve}, this cancellation can be incomplete. The residual energy growth is then controlled by the dynamics of the Goldstone sector rather than by the weak gauge couplings themselves \cite{Contino:2010mh}.

\subsection{Goldstone equivalence and the high-energy longitudinal sector}

We consider a generic electroweak symmetry-breaking sector whose low-energy dynamics contains the Goldstone bosons eaten by the $W$ and $Z$. The detailed coset will not be important. In a composite realization, the characteristic Goldstone decay constant is denoted by $f$, and strong resonances appear at $m_*\sim g_*f$, with $1\lesssim g_*\lesssim 4\pi$.

In the regime $m_W,m_Z,m_h\ll E\ll m_*$, the Goldstone equivalence theorem gives
\begin{equation}
\mathcal A(W_L^a\cdots)=\mathcal A(\pi^a\cdots)+\mathcal O\!\left(\frac{m_W}{E}\right),
\end{equation}
up to the usual perturbative and wave-function corrections. The leading high-energy longitudinal amplitudes are therefore controlled by the Goldstone sector. For a generic nonlinear sigma model, the leading derivative interactions give parametrically $\mathcal A(\pi\pi\to\pi\pi)\sim c_\pi s/f^2$, where $c_\pi$ depends on the Goldstone geometry and on the scattering channel. Throughout, the gaugeless limit means that $g$ and $g'$ are taken to zero while the strong-sector parameters, the vacuum misalignment, and the renormalized Goldstone EFT parameters are held fixed. At exactly $g=g'=0$ the vector bosons are massless and have no longitudinal polarization, so statements about $W_L$ amplitudes refer to the limiting massive-vector amplitude or, equivalently, to the Goldstone amplitude.

The minimal $SO(5)/SO(4)$ composite Higgs model provides a useful example, although it will not be assumed in what follows. We take custodial symmetry to be approximately preserved, so that the custodial-breaking operator $\mathcal O_T$ is suppressed and does not affect the leading energy growth \cite{Liu:2018qtb,Liu:2018vel}.  Then, one has $a=\sqrt{1-\xi}$, with $\xi=v^2/f^2$ and $v\simeq246\,{\rm GeV}$, and the incomplete cancellation of the high-energy longitudinal amplitude leaves, schematically,
\begin{equation}
\mathcal A(W_LW_L\to W_LW_L)\supset(1-a^2)\frac{s}{v^2}=\frac{s}{f^2} \sim \frac{g_*^2 s}{m_*^2}.
\end{equation}
This contribution arises from the dimension-six operator
$\mathcal O_H = \frac{g_*^2}{2 m_*^2}\partial_\mu (H^\dagger H)\,\partial^\mu (H^\dagger H)$, with $H$ the Higgs doublet.
The crucial point for our purposes is that it survives the formal limit $g,g'\to0$;  the vacuum misalignment is generated mainly
by the top-sector couplings.\footnote{There are additional contributions proportional to the Higgs quartic coupling and its modifications. They do not grow with energy and arise at loop level from the explicit breaking of the strong-sector global symmetry, dominated by the top-quark sector.} The strong-sector coupling $g_*$ enters indirectly through the resonance scale and higher-derivative corrections, while the weak couplings provide perturbative deformations of the leading Goldstone dynamics.

Comparing the characteristic energy-growing contribution $E^2/f^2$ with non-growing weak tree contributions of order $g^2$ or $g'^2$ suggests the parametric regime $E\gg gf,g'f$, subject also to $E\ll m_*$. This comparison applies to hard scattering at fixed angle and to channels with a nonzero energy-growing Goldstone amplitude. Near a forward or backward exchange pole, a gauge contribution behaves as $g^2s/(t-m_V^2)$ or $g^2s/(u-m_V^2)$; dominance of $s/f^2$ then additionally requires $|t-m_V^2|\gg g^2f^2$ and the analogous condition in the $u$ channel \cite{Contino:2010mh}. At fixed nonzero $g$, electroweak Sudakov logarithms of order $g^2\log^2(s/m_W^2)/(16\pi^2)$ also prevent a literal all-orders statement that the gaugeless approximation improves monotonically with energy \cite{Denner:2000jv}. In the appropriate hard-scattering window, however, the leading longitudinal dynamics is well approximated by the gaugeless Goldstone theory.

\subsection{The gaugeless gauge sector and its one-form symmetries}

For canonically normalized weak gauge fields, and with $W^a$ denoting one-forms, $F_W^a=dW^a+(g/2)\,\epsilon^{abc}W^b\wedge W^c$, while for the hypercharge field $F_Y=dB$. In the perturbative gaugeless limit, the non-Abelian term disappears, $F_W^a\to dW^a$, and the gauge fields decouple from the electroweak currents. Restricting to the bosonic Goldstone/gauge subsector, the leading EFT therefore takes the schematic form
\begin{equation}
\mathcal L_{\rm EFT}^{(0)}=\mathcal L_{\rm EWSB}[\pi,h,\ldots]-\frac14\sum_{I=1}^4F_{\mu\nu}^IF^{I\mu\nu},
\end{equation}
where $A^I=(W^1,W^2,W^3,B)$. The leading longitudinal amplitudes live in the electroweak symmetry-breaking sector, while the decoupled gauge fields form a spectator Maxwell sector. The Goldstones are neutral under the one-form symmetries of this spectator sector. Consequently, the one-form symmetry does not generate the leading longitudinal amplitude; rather, the Goldstone description of $W_L$ scattering and the enhanced one-form symmetry are parallel consequences of the same decoupling limit.

For each local Abelian gauge field, $F^I=dA^I$, the source-free Maxwell equation and the Bianchi identity give two conserved two-form currents,
\begin{equation}
\mathcal J^I_e=F^I,\qquad d\star\mathcal J^I_e=0,
\qquad
\mathcal J^I_m={\star F^I},\qquad d\star\mathcal J^I_m=0,
\end{equation}
where normalization has temporarily been suppressed. These equations define the Lie algebra of four electric and four magnetic one-form transformations. The electric transformations act on Wilson lines and the magnetic transformations act on 't~Hooft lines.

A compact group statement requires a charge lattice. For one factor, let $a_I=e_I A_I$ be a faithfully normalized compact connection and $f_I=da_I=e_I F^I$, so that
\begin{equation}
S_I=-\frac{1}{2e_I^2}\int f_I\wedge \star f_I .
\end{equation}
In the absence of charged defects, convenient charge-normalized currents are
\begin{equation}
j^I_e=\frac{f_I}{e_I^2},\qquad
j^I_m=\frac{\star f_I}{2\pi}.
\end{equation}
Their periods and the spectrum of genuine lines determine the global symmetry. If all four factors have the standard compact Maxwell line spectrum, the group is that of Eq.~\eqref{eq:group}. In the four-dimensional Coulomb phase these symmetries have no explicit breaking, but both continuous factors are spontaneously broken, and the photon is the associated generalized Goldstone mode. The electric and magnetic factors also possess the familiar mixed 't~Hooft anomaly \cite{Gaiotto:2014kfa}. These properties are already saturated by the spectator gauge sector and do not, by themselves, constrain neutral Goldstone scattering.

The local conservation laws are not restricted to the quadratic Maxwell action. Consider
\begin{equation}
\mathcal L=\mathcal L(F^I,\partial F^I,\pi,\partial\pi,\ldots),
\end{equation}
where the remaining fields are globally defined and electrically neutral. Define the antisymmetric constitutive tensor
\begin{equation}
H_I^{\mu\nu}=-2\left[
\frac{\partial\mathcal L}{\partial F^I_{\mu\nu}}
-\partial_\rho
\frac{\partial\mathcal L}{\partial(\partial_\rho F^I_{\mu\nu})}
+\cdots\right],
\qquad G_I=\star H_I .
\end{equation}
The gauge-field equation is then
\begin{equation}
dG_I=0,
\end{equation}
up to the chosen normalization. For Maxwell theory, $H_I=F^I$ and $G_I=\star F^I$. The Bianchi identity $dF^I=0$ is unchanged. Interactions such as
\begin{equation}
(F_{\mu\nu}^IF^{J\mu\nu})^2,
\qquad
F_{\mu\nu}^IF^{J\mu\nu}(\partial\pi)^2
\end{equation}
therefore deform the electric current and generate nontrivial amplitudes without violating the local conservation laws. The magnetic current is conserved as long as there are no light magnetic monopoles, by the Bianchi identity. This conclusion applies to the local action and the specified defect sector. For a periodic scalar with an axion-like coupling $\vartheta F\wedge F$, for example, a locally improved current need not define a globally continuous electric symmetry, and discrete and higher-group structures can replace the naive product \cite{Brennan:2020ehu}.

\subsection{Symmetry compatibility and weak-spurion matching}

The existence of an allowed local operator does not determine its coefficient. In the conventional composite Higgs construction, the electroweak gauge fields are elementary sources that couple to strong-sector currents through $gW_\mu^aJ_a^\mu+g'B_\mu J_Y^\mu$. Every external canonical electroweak field in strong-sector matching consequently carries a weak spurion \cite{Giudice:2007fh,Liu:2016idz}. Suppressing dimensions, strong couplings, and possible loop factors, one expects
\begin{equation}
C_{(\partial\pi)^2F_IF_J}=\mathcal O(g_Ig_J),
\qquad
C_{F_IF_JF_KF_L}=\mathcal O(g_Ig_Jg_Kg_L).
\end{equation}
Both operators are compatible with the Abelian one-form currents, but their coefficients vanish in the conventional gaugeless limit. In this case, the matching at exactly $g=g'=0$ gives a Goldstone EFT times a free Maxwell spectator sector.

A broader interacting Abelian EFT is possible if field-strength couplings are independent interactions rather than consequences of weakly gauging a strong-sector current. This is the strong-multipolar, or Remedios, scenario of Ref.~\cite{Liu:2016idz}: the minimal couplings are controlled by $g,g'$, while the multipolar interactions remain controlled by $g_*$ when the weak couplings vanish. The power counting and the composite Higgs realizations of this scenario were developed in Ref.~\cite{Liu:2016idz}. The one-form language adds a precise statement of what the limit preserves, and leads to the following classification.

Every operator receives two labels, which answer distinct questions. The first is a symmetry label: treating the Wilson coefficient as independent, one asks whether the operator is compatible with the limiting conservation laws $dF^I=0$ and $dG_I=0$. The second is a matching label: for a specified ultraviolet realization, one determines the leading weak-spurion dependence of that coefficient. Schematically,
\begin{equation}
\mathcal O_k\longleftrightarrow
\bigl(\sigma_k;n_k,n'_k\bigr),
\qquad
C_k(g,g')\sim g^{n_k}g'^{\,n'_k},
\end{equation}
where $\sigma_k$ records whether the operator preserves or breaks the limiting one-form currents. Table~\ref{tab:labels} lists representative operators.

\begin{table}[t]
\caption{Two-label classification of representative operators. The
second column records compatibility with the limiting one-form currents;
the third (``Conv.=conventional'') and fourth give the leading order in the weak
couplings of the Wilson coefficient in conventional composite Higgs
models and in a Remedios-type realization, up to strong couplings, loop factors and mass
scales. $\epsilon_{abc}F^3$ stands for
$\epsilon_{abc}W^{a\nu}_\mu W^b_{\nu\rho}W^{c\rho\mu}$.}
\label{tab:labels}
\begin{ruledtabular}
\begin{tabular}{lcccc}
Operator & 1-form & Conv. & Remedios & Channel\\
\hline
$(\partial\pi)^4$ & yes & $g^0$ & $g^0$ & $LL\to LL$\\
$(\partial\pi)^2F_W^2$ & yes & $g^2$ & $g^0$ & $LL\to TT$\\
$F_W^4$ & yes & $g^4$ & $g^0$ & $TT\to TT$\\
$F_W^2F_B^2$ & yes & $g^2g'^2$ & $g^0g'^0$ & $TT\to TT$\\
$\epsilon_{abc}F^3$ & yes & $g^3$ & $g^0$ & $TT\to TT$\\
$W\!\cdot\!J$ coupling & no & $g$ & $g$ & ---\\
$W$ self-coupling & no & $g$ & $g$ & ---
\end{tabular}
\end{ruledtabular}
\end{table}

The operators $(\partial\pi)^4$, $(\partial\pi)^2F_W^2$, and $F_W^4$ are all compatible with the Abelian limiting currents. In a conventional composite Higgs model, however, their coefficients begin, respectively, at orders $g^0$, $g^2$, and $g^4$, and the mixed operator $F_W^2F_B^2$ begins at order $g^2g'^2$. In a Remedios-type realization, the same field-strength operators can instead have coefficients of order $g^0g'^0$, controlled by $g_*$. Conversely, interactions involving charged currents or the non-Abelian gauge self-coupling explicitly violate some of the limiting one-form conservation laws. The symmetry label therefore does not determine the weak-coupling order; keeping the two labels separate prevents symmetry compatibility from being mistaken for survival in the gaugeless matching limit.

At finite weak couplings, covariant derivatives couple the gauge potentials to electroweak currents and the weak field strength becomes non-Abelian. In canonical perturbative normalization, one may write schematically $dG_I\sim g_I\,\star J_I+\cdots$. The factor $g_I$ is useful for amplitude power counting, but it should not be interpreted as a uniformly small violation of a charge-normalized one-form Ward identity. For $f_I=e_IF^I$ in a compact Abelian example, the charge-normalized equation is
\begin{equation}
d\left(\frac{\star f_I}{e_I^2}\right)=\star J_I.
\end{equation}
A unit-charge worldline is therefore an order-one endpoint for a Wilson line even when $e_I$ is small. Approximate one-form symmetry is operationally useful only after specifying a sector of observables in which charged-worldline effects are absent or perturbatively suppressed \cite{Cherman:2023xok}.

\emph{What ``approximate'' means.} Two different notions of an approximate electric one-form symmetry should be distinguished. (A) If all charged states have a mass $m$, then at energies $E\ll m$ Wilson lines effectively cannot end: integrating out the charged states generates only local operators, such as $F^4/m^4$, that preserve the electric current, and the symmetry is a genuine emergent symmetry of the infrared theory, broken only by effects that vanish with the mass gap. At $E\gtrsim m$ there is no such symmetry. (B) If charged states are light but weakly coupled, the electric symmetry is explicitly broken at all energies, since Wilson lines can end on the light charges, and the charge-normalized Ward identity above is violated at order one. What the small coupling controls is not the size of this violation but the strength with which the gauge fields interact with charged matter: every insertion of the charged current into a gauge-sector amplitude costs a power of $e_I$. In this case the symmetry is exact only in the limit $e_I\to0$, where the gauge sector decouples, and at finite coupling it organizes gauge-sector amplitudes as a spurion expansion around that limit. The electroweak sector at energies far above the quark and lepton masses is of type (B) for the electric one-form symmetries: the light SM fermions carry $SU(2)_W$ and hypercharge, so these symmetries are meaningful here only as symmetries of the gaugeless limit, with their breaking counted by powers of $g$ and $g'$. This is why they cannot supply information beyond spurion counting. The heavy composite resonances at $m_*$ are, in contrast, of type (A).

The magnetic sector must be treated separately. For hypercharge, $dF_Y=0$ continues to hold at finite $g'$ in the absence of monopoles, and electrically charged matter, however light, does not affect it. The magnetic one-form symmetry of hypercharge is therefore exact up to the scale of magnetic monopoles, i.e.\ at all accessible energies, and it is the one genuine one-form symmetry of the electroweak sector away from the gaugeless limit. For $SU(2)_L$, the three individual Abelian magnetic currents cease to be separately gauge invariant once $g\neq0$, and their Abelian Bianchi identities are replaced by $DF_W=0$.

A transparent organization is therefore
\begin{equation}
\mathcal L=\mathcal L_{\rm EWSB}^{(0)}
+\mathcal L_{\rm Maxwell}
+\sum_k C_k(g,g')\,\mathcal O_k .
\end{equation}
The leading Goldstone contribution $\mathcal A_{LL\to LL}\sim s/f^2$ is compatible and has zeroth weak-spurion order. Minimal gauge-current couplings break the electric one-form current, whereas conventional field-strength portals preserve the limiting current but begin at positive powers of $g$ and $g'$. In the Remedios scenario, transverse $W_TW_T$ scattering can instead be dominated by one-form-compatible higher-derivative interactions,
\begin{equation}
\mathcal A(W_T W_T\to W_TW_T) \sim  g_*^2 \frac{ s^2}{m_*^4},
\end{equation}
in the energy window $\sqrt{g/g_*}\,m_*\ll E\ll m_*$. Such amplitudes are generated, for example, by the operator
$\mathcal{O}_{3W} =  \frac{g_*}{3!\, m_*^2}\, \epsilon_{abc}\, W_\mu^{a\nu}W^b_{\nu\rho}W^{c\rho\mu}$, which in the gaugeless limit is a polynomial in the Abelian field strengths and hence compatible with the limiting currents. Note that once the gauge coupling $g$ is turned on, this operator can be probed at the LHC through diboson processes $q \bar q \rightarrow W_T W_T$ due to the large parton luminosities of quarks and antiquarks~\cite{Franceschini:2017xkh,Liu:2018pkg,Panico:2017frx,Azatov:2017kzw}.  

The limiting one-form structure is technically natural in a perturbative EFT sense. Writing $\epsilon=g/g_*$ and $\epsilon'=g'/g_*$, the limit $\epsilon,\epsilon'\to0$ restores the Abelianized gauge theory and its electric and magnetic one-form conservation laws. Radiative corrections therefore cannot generate unsuppressed symmetry-breaking interactions in this limit; their coefficients must carry the appropriate weak spurions. At finite coupling, however, dynamical charged fields remain genuine endpoints of Wilson lines, so small $g$ does not define a uniformly small breaking of charge-normalized one-form Ward identities. The symmetry should consequently be understood as a technically natural spurionic organization of perturbative amplitudes, rather than as an exact global one-form symmetry at finite $g$.

Its usefulness is also energy dependent. For hard longitudinal scattering, the gaugeless contribution scales as $E^2/f^2$, whereas ordinary weak contributions scale as $g^2$ or $g'^2$. The one-form-symmetric organization is therefore most useful in the window
\begin{equation}
\max(gf,g'f)\ll E\ll m_*\sim g_*f,
\end{equation}
away from forward and backward exchange poles. In the lower-energy region $m_W\ll E\ll gf$, the equivalence theorem may hold while weak interactions still dominate the amplitude. The limiting symmetry then remains encoded in the EFT but does not organize the leading observable, much as chiral symmetry ceases to be the most economical description of processes far below the pion mass. At $E\sim m_*$, the derivative expansion itself fails and the ultraviolet resonance spectrum must be included.

\subsection{Polarization and field-strength interactions}

The separation between Goldstone and gauge-field dynamics is also visible directly in the field strength. For an on-shell massive vector, $F_{\mu\nu}=i(p_\mu\epsilon_\nu-p_\nu\epsilon_\mu)$. At high energy, $\epsilon_L^\mu=p^\mu/m_W+\mathcal O(m_W/E)$, so the leading term cancels in the antisymmetric combination and $F_{\mu\nu}(W_L)=\mathcal O(m_W)$, whereas $F_{\mu\nu}(W_T)=\mathcal O(E)$. Pure field-strength operators therefore probe transverse polarizations more directly than the leading Goldstone derivative interactions.

This fact, however, should not be confused with a one-form selection rule. A symmetry-preserving interaction such as $(\partial\pi)^2F_{\mu\nu}F^{\mu\nu}$ can generate $\pi\pi\to AA$ at $g=g'=0$, and hence the limiting $LL\to TT$ amplitude, if its coefficient remains finite. Similarly, $(F_{\mu\nu}F^{\mu\nu})^2$ generates transverse-vector scattering. In conventional weak-current matching these coefficients vanish with the corresponding gauge spurions; in a Remedios-type EFT they need not. Polarization is therefore not a proxy for one-form charge, and a transverse final state does not by itself diagnose either the presence or the breaking of a one-form symmetry.

\section{Phenomenological reach and routes to stronger constraints}
\label{sec:phenomenology}

\subsection{Collider interpretation}

The source-free laws $dF^I=0$ and $dG_I=0$ characterize, to all orders in a local derivative expansion, which interactions are compatible with the Abelian limiting currents. They do not decide which of those interactions survive the gaugeless matching of a conventional composite Higgs model. As Table~\ref{tab:labels} shows, $(\partial\pi)^4$, $(\partial\pi)^2F^2$, and $F^4$ are all compatible and populate, respectively, the limiting $LL\to LL$, $LL\to TT$, and $TT\to TT$ channels, while their Wilson coefficients have different weak-spurion orders. A measurement of transverse scattering would thus discriminate between conventional and Remedios-type matching, i.e.\ between the third and fourth columns of the table. Both share the limiting one-form symmetry, but realize it differently. If all charged states carry charges of order one, so that the one-form-violating minimal couplings are of order $g$ and $g'$, a transverse amplitude parametrically larger than $g^2$ at $E\gg\sqrt{g/g_*}\,m_*$ can only come from one-form-compatible operators with unsuppressed coefficients. Its observation would therefore show that the transverse sector of the gaugeless limit is strongly interacting, with deviations from the limiting conservation laws in transverse amplitudes controlled by $\epsilon=g/g_*$, much as chiral symmetry organizes the strongly interacting pions. If instead transverse scattering is suppressed by $g$ and $g'$, the limiting transverse sector is a free Maxwell theory, whose one-form symmetry is exact only because nothing interacts; it then adds nothing beyond spurion counting. In both cases the statement concerns the gaugeless limit and its spurion expansion, in the sense (B) of Sec.~\ref{sec:longitudinal}, not an approximate symmetry of the full theory at finite coupling.

This also clarifies the relation to high-energy helicity selection rules \cite{Azatov:2016sqh}. Helicity classifies Lorentz structures of amplitudes, whereas the one-form analysis classifies compatibility with the limiting conservation laws. Goldstone derivative interactions populate the longitudinal zero-helicity sector, while field-strength operators populate nonzero-helicity sectors without necessarily violating a one-form current. The two classifications are independent, and the one-form symmetry does not explain the known helicity selection rules.

Nor does a field-strength interaction uniquely diagnose neutral ultraviolet physics. Heavy electrically charged states are endpoints of Wilson lines in the ultraviolet, yet after they are integrated out they generate local operators such as $F^4$ in an EFT containing no dynamical charged states. Observing transverse scattering or a field-strength portal can therefore distinguish interaction structures, but by itself cannot determine the charge spectrum of the new sector. The Remedios framework \cite{Liu:2016idz} is the relevant benchmark when such multipolar interactions remain strong as $g,g'\to0$.

\subsection{From spectator currents to 2-group constraints}

The limitation of the gaugeless argument is visible in the factorization that holds for conventional matching,
\begin{equation}
\mathcal T_{g=g'=0}
=\mathcal T_{\rm EWSB}\otimes\mathcal T_{\rm Maxwell}^{\otimes4}.
\end{equation}
Many inequivalent Goldstone theories can be tensored with the same spectator Maxwell sector. Its one-form symmetry therefore cannot determine the Higgs coset, its curvature, or the coefficients of Goldstone scattering. In a Remedios-type realization the factorization fails, because the multipolar interactions couple the two sectors at order $g_*$; but, as shown above, these interactions are compatible with the one-form symmetry and are not constrained by it. A stronger organizing principle must connect the extended-operator sector to the flavor symmetry of the composite dynamics.

Such a structure arises when the magnetic one-form symmetry of an Abelian gauge field is tied to the flavor symmetry of the strong sector, which is the subject of the companion paper~\cite{Companion}. Consider an additional Abelian gauge field $U(1)_C$, with no light magnetic monopoles, that commutes with the flavor group $G$ of the strong sector, and suppose that the triangle diagrams with one $U(1)_C$ current and two $G$ currents do not vanish. Upon gauging $U(1)_C$, these mixed anomalies, encoded in a quantized class $\Theta=\sum_i\kappa_i\,c_2(F_{G_i})$, where $c_2$ is the second Chern class, combine $G$ and the magnetic one-form symmetry of $U(1)_C$ into a 2-group \cite{Cordova:2018cvg,Benini:2018reh},
\begin{equation}
\mathbb G=G^{(0)}\times_\Theta U(1)^{[1]}_{m,C},
\end{equation}
under which a flavor rotation is accompanied by a shift of the two-form background coupled to the magnetic current. Unlike the spectator one-form symmetries of the gaugeless limit, this structure constrains the pNGB sector directly: a massless $U(1)_C$ photon requires either that $G$ be spontaneously broken to a subgroup $H$ with $\Theta|_H=0$, the anomaly then being carried by the Goldstone bosons through a quantized Goldstone--Wilczek coupling, or that the infrared contain massless $U(1)_C$-charged fermions. Because $\Theta$ is quantized, this holds for any value of the $U(1)_C$ coupling.

Gauged subgroups of $G$, in particular the electroweak group, must have vanishing mixed anomaly with $U(1)_C$ by gauge-anomaly cancellation, so $\Theta$ cannot involve the electroweak directions. For cosets with a simple global group, such as $SO(5)/SO(4)$, $SU(4)/Sp(4)$ and $SU(5)/SO(5)$, every direction of $G$ then has the same sign of the triangle coefficient, and the class must vanish. In particular, the custodial factors cannot carry opposite anomalies: both $SU(2)_L$ and $SU(2)_R$ have embedding index one in $SO(5)$, so $c_2(SO(5))|_{SO(4)}=c_2(F_L)+c_2(F_R)$, and a $U(1)_C$ commuting with $SO(5)$ contributes with the same sign to both. A non-trivial 2-group arises naturally instead in QCD-like cosets $SU(N_f)_L\times SU(N_f)_R/SU(N_f)_V$ with gauged hyperbaryon number, for which $\Theta=\kappa[c_2(F_L)-c_2(F_R)]$, now with $L$ and $R$ the chiral flavor factors. The composite Higgs vacuum is then compatible with a massless photon, while the hyperbaryons carry $U(1)_C$ charge $\kappa$, are exactly stable, and form a symmetric relic.

For the Remedios vector itself, the conclusion is negative. Multipolar interactions of order $g_*$ require the vector to be part of the strong dynamics, so its magnetic one-form symmetry emerges only at $m_*$. The Ward identities of a flavor symmetry that is exact above $m_*$, as the symmetry protecting the Higgs must be, then forbid a non-trivial class. A composite Remedios vector therefore carries no 2-group with the UV flavor symmetry. When it is the hypercharge boson, whose magnetic one-form symmetry is the one that survives at finite coupling, this becomes a selection rule on the ultraviolet constituents: the $SO(5)$-weighted sum of their $U(1)_X$ charges must vanish~\cite{Companion}. In neither case does the 2-group constrain the Remedios coefficients that control hard transverse-vector scattering; its consequences concern the vacuum, the spectrum and the ultraviolet completion.

\section{Conclusions}
\label{sec:conclusions}

The gaugeless limit of composite Higgs models has an enhanced one-form symmetry, but this symmetry is a spectator. It is compatible with all local interactions of field strengths and neutral fields, it does not generate or constrain the Goldstone dynamics that controls longitudinal scattering, and it implies no polarization or helicity selection rule. Its practical value is a two-axis classification of EFT operators, by symmetry compatibility and by weak-spurion order, in which the Remedios scenario appears as one-form-compatible field-strength interactions that survive at zeroth order in the weak couplings. Because the Standard Model contains light charged fermions, the electric one-form symmetry is meaningful only as a symmetry of the gaugeless limit, with its breaking counted by powers of $g$ and $g'$; the magnetic one-form symmetry of hypercharge, in contrast, is exact up to the monopole scale. Whether the gaugeless limit has a non-trivial transverse sector is an experimental question: strong transverse-vector scattering would show that it is strongly interacting, with deviations suppressed by $g/g_*$, whereas transverse scattering suppressed by $g$ and $g'$ would show that it is free. By itself, the one-form symmetry provides no new collider selection rule. A genuine constraint requires either independent strong multipolar dynamics, which the one-form symmetry permits but does not predict, or a 2-group that ties the magnetic one-form symmetry of an additional gauge field to the flavor symmetry of the pNGB sector. The latter restricts the vacuum and spectrum of the composite sector, is available only for suitable cosets, and is absent for a composite Remedios vector \cite{Companion}.

\begin{acknowledgments}
We acknowledge the use of Claude Opus 5.5 by Anthropic and ChatGPT-5.6 Sol by OpenAI to help with drafting and computations. M.A. is grateful to Nankai University for hospitality where this project was initiated. M.A. is supported by the STFC consolidated grant UKRI4226.  The work of NC is partially supported by the National Natural Science Foundation of China (under Grant No. 12275140) and Nankai University. The work of DL was partially supported by the National Natural
Science Foundation of China under Grants No. 12321005 and partially supported by the Shandong Provincial Department of Science and Technology under Project No. TQ012025001.

\end{acknowledgments}

\bibliography{references}

\end{document}